# Effect of Salts on Phase Transition in Native Tendon Collagen – an NMR Study

Alexander M. Panich*

[1]*Department of Physics, Ben-Gurion University of the Negev, P.O.Box 653, 8410501 Beer-Sheva, Israel*

* email: pan@bgu.ac.il

## Abstract

We present a solid-state NMR study of the effect of KCl and NaCl on the phase transition behavior in native collagen, which makes up 85% of the bull's tendon. It was found that adding these salts lowers the phase transition temperature, indicating that this parameter is highly sensitive to ionic species. The observed phenomenon is explained by an increase in the rate of proton exchange (i) between water molecules and (ii) between water molecules and hydrogen atoms of collagen fibers, with which water forms hydrogen bonds. The accelerated exchange shortens the average lifetime of proton pairs and shifts the phase transition toward lower temperatures. Additional mechanisms that contribute to the averaging of local magnetic fields at the hydrogen nuclei of mobile water molecules are also discussed.

# 1. Introduction

Fibril-forming collagens are the main structural proteins of skin, cartilage, tendons, bones, blood vessel walls, and internal organs. In the body, these collagens form insoluble networks of fibrous bundles that act as scaffolds, providing structural integrity and shape [1,2]. In addition to their biological functions, collagens possess considerable commercial importance as natural scaffolds used in the medical, pharmaceutical, food, and leather industries [1,2]. The most abundant sources of collagen for biomaterial applications are connective tissues such as tendons, bones, and skin [3]. For example, bovine tendon is 85% collagen.

Over the past 70 years, numerous studies have been devoted to understanding collagen structure and behavior. Most of these investigations have been conducted on collagen solutions and gels in various media (e.g., [4–8]) including studies related to protein denaturation [9–12]. Typically, such work has involved collagen that underwent alkaline or enzymatic treatment to remove associated keratins, elastic fibers, and reticular tissues (e.g., [13,14]), followed by vacuum drying at temperatures around 100 °C. These treatments inevitably modify collagen and lead to the loss or destruction of its supramolecular organization. Consequently, there was a need to study native collagen, which is found directly in living tissue and was not subjected to chemical or thermal damage. Such an investigation, carried out using nuclear magnetic resonance (NMR), led to the discovery of a phase transition in native collagen occurring near –4 °C [15]. This effect was later confirmed and further studied using both NMR and differential scanning calorimetry (DSC) techniques [16–20].

NMR is one of the most important methods for studying collagen. Over the past six decades, solid-state NMR techniques have provided a substantial amount of information on the structural and dynamical features of native collagen tissues [21–24, 29, 30, 36, 37]. These studies included the investigation of NMR spectra [21-24, 29, 30, 36, 37], relaxation rates [25-35, 37], and their angular dependence due to partially averaged dipole-dipole interactions of the nuclear spins of water molecules in rat tails, as well as in the Achilles tendons of cattle, dogs, pigs, bulls, and humans, various types of cartilage, and other collagen-rich tissues.

One of the important fundamental problems in the study of biological systems is an understanding the mechanisms of salt–protein interactions. Similar studies have been conducted repeatedly [4, 13, 14, 38–45]; however, due to the aforementioned sample preparation procedures, most were not performed on native collagen. Exceptions include several NMR and dilatometric studies [22, 24, 41–45].

Berendsen and Migchelsen [22, 43] observed that the addition of certain salts to hydrated collagen produced effects on the proton NMR spectra similar to those caused by increasing temperature. For instance, in collagen fibers placed in 10 mM phosphate buffer without added salt and then dried to 80 % humidity or less, no splitting of the water proton NMR line was detected. In contrast, pronounced splitting appeared in distilled water. Introducing NaCl at a concentration three times higher than that of the phosphate buffer caused the splitting to reappear, indicating that phosphate ions disrupt the structure of water.

This phenomenon was interpreted as an indication that certain salts enhance the rate of proton exchange between water molecules [23, 24]. Supporting evidence was provided by MRI and NMR studies of phosphate buffer effects on water dynamics in tendons and cartilage [43,44] immersed in normal saline (NaCl solution) and highly concentrated phosphate-buffered saline (PBS). In the proton CPMG experiment on tendons, the spin-spin relaxation of the tissue was found to be anisotropic and have two populations. When immersed in saline, the spin-spin relaxation times $T_2$ were short and their relative populations were anisotropic. When immersed in PBS, the $T_2$ values increased and their relative populations became isotropic. These results, confirmed by double quantum filtering (DQF) NMR experiments [44,45], were interpreted as a catalytic effect of phosphate ions on proton exchange among water molecules. In contrast, KCl and $CaCl_2$ solutions showed no significant influence on $T_2$ or DQF signals in cartilage.

However, the specific effect of salts on the phase transition in collagen has not been investigated in these previous studies. To our knowledge, the only study addressing this aspect employed dilatometric measurements [41], which revealed that the phase transition temperature shifts toward lower values upon salinization, differing from the behavior observed in pure (unsalted) collagen.

From the above, it can be concluded that the influence of salts on the phase transition of collagen remains insufficiently explored. In the present work, we report a study of the effects of KCl and NaCl on the phase transition in native bovine collagen, conducted using the solid-state NMR method. The results demonstrate that the phase transition temperature is a highly sensitive indicator of the influence of salts on collagen properties.

## 2. Experimental

Native bovine Achilles tendons obtained from 5- and 6-year-old bulls were used in this study. Samples were examined in their native state and after immersion in NaCl and KCl aqueous solutions for 3.5 h and 16 h, respectively. The longer treatment time ensured sufficient diffusion of $Na^+$ and $K^+$ ions into the collagen matrix and the establishment of dynamic equilibrium in the solution – collagen system. The collagen content of this tendon tissue is approximately 85 % of the dry weight, with the remainder consisting mainly of elastin (≈ 4.9 %) and polysaccharides [16]. The collagen fibers are well oriented along the tendon axis.

$^1H$ NMR measurements were performed using a home-built broadband continuous wave (CW) solid-state NMR spectrometer over the temperature range from –32 °C to +21 °C. The recorded spectra correspond to the first derivatives of the absorption lines of water protons forming the hydration shell around collagen molecules. Measurements were performed with small modulation amplitude to resolve a narrow resonance line originating solely from mobile water molecules. These spectra are sensitive to changes in water dynamics, phase transitions, and alterations in the collagen structure. To obtain the highest spectral resolution, all measurements were carried out at an orientation angle of $\beta = 0°$, i.e., with the external magnetic field parallel to the collagen fiber direction.

## 3. Results and discussion

As shown by Pake [46], in a solid containing isolated water molecules, the intramolecular dipole-dipole coupling between the two hydrogen nuclear spins produces a doublet with a separation of $\Delta\nu = 2\alpha(3\cos^2\beta - 1)$, where $\beta$ is the angle between the proton-proton (p-p) vector and the applied magnetic field, and $\alpha = \frac{3}{2}\mu r^{-3}$ [46]. Here $r$=1.58 Å is the distance between hydrogen atoms in a water molecule, and $\mu$ is the proton magnetic moment. The calculation yields $\alpha$=22.99 kHz [46], and the maximal splitting is 91.97 kHz. Numerous studies have shown that bovine collagen consists of well-oriented fibers that exhibit a distinct angular dependence in the $^1H$ NMR spectra [16, 22, 47].

If a water molecule rotates at a rate much greater than the frequency corresponding to this dipolar splitting, the angle $\beta$ fluctuates rapidly, and the dipolar interaction is averaged by the molecular motion. In this case, the observed splitting is reduced by a factor of $\frac{1}{2}(3\cos^2\theta - 1)$ [47-50], where $\theta$ is the angle between the external magnetic field and the molecular rotation axis.

Water molecules in collagen are located in longitudinal cavities between the polypeptide chains of the triple helix and between the fibrils. Due to the axial packing of collagen molecules, then, according to the theory [47, 48], the local magnetic field on the protons of water molecules averaged by the motion should have axial symmetry corresponding to the symmetry of the sample itself. Consequently, the angular dependence for the splitting of a resulting narrow doublet follows the relation $\alpha(3\cos^2\theta - 1)$ characteristic of systems with axial symmetry. This behavior has indeed been observed experimentally in collagen [16, 22, 24, 30, 47].

The $^1H$ NMR spectra of bovine collagen recorded at different temperatures are shown in Figure 1. All spectra were obtained with the external magnetic field oriented parallel to the collagen fibers. Each spectrum consists of a weak singlet and an intense narrow doublet mentioned above, characteristic of mobile water molecules. The splitting of the doublet is significantly smaller than that observed for “rigid” molecules. This reduction arises from molecular motion, which leads to partial motional averaging of the intramolecular dipole–dipole interactions between nuclear spins and, consequently, to the appearance of a distinct fine structure in the NMR spectra.

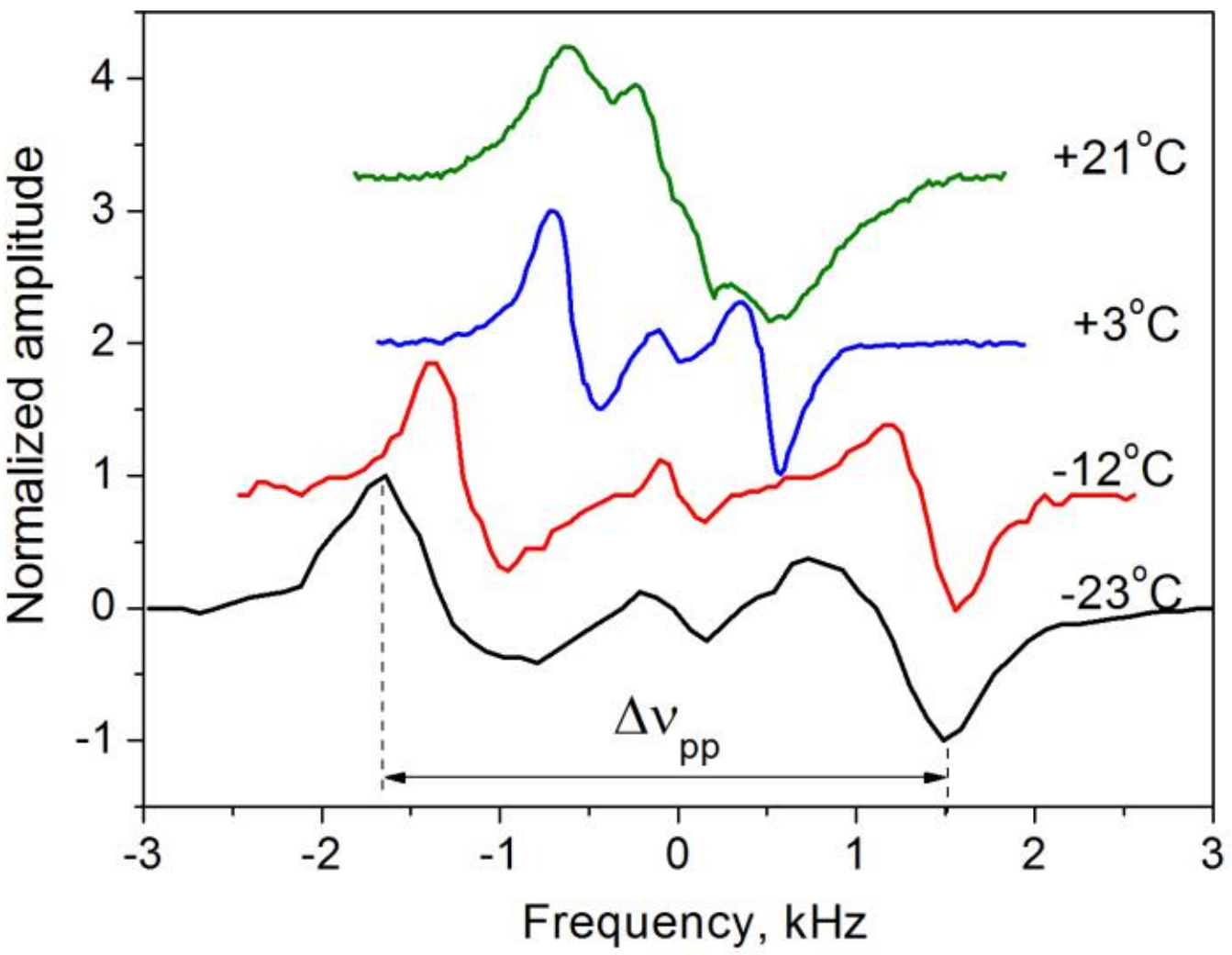

Figure 1. Proton magnetic resonance spectra (first derivative of the absorption line) of water molecules in native bovine tendon at different temperatures. $\Delta\nu_{pp}$ is the doublet splitting between the peaks of the spectra.

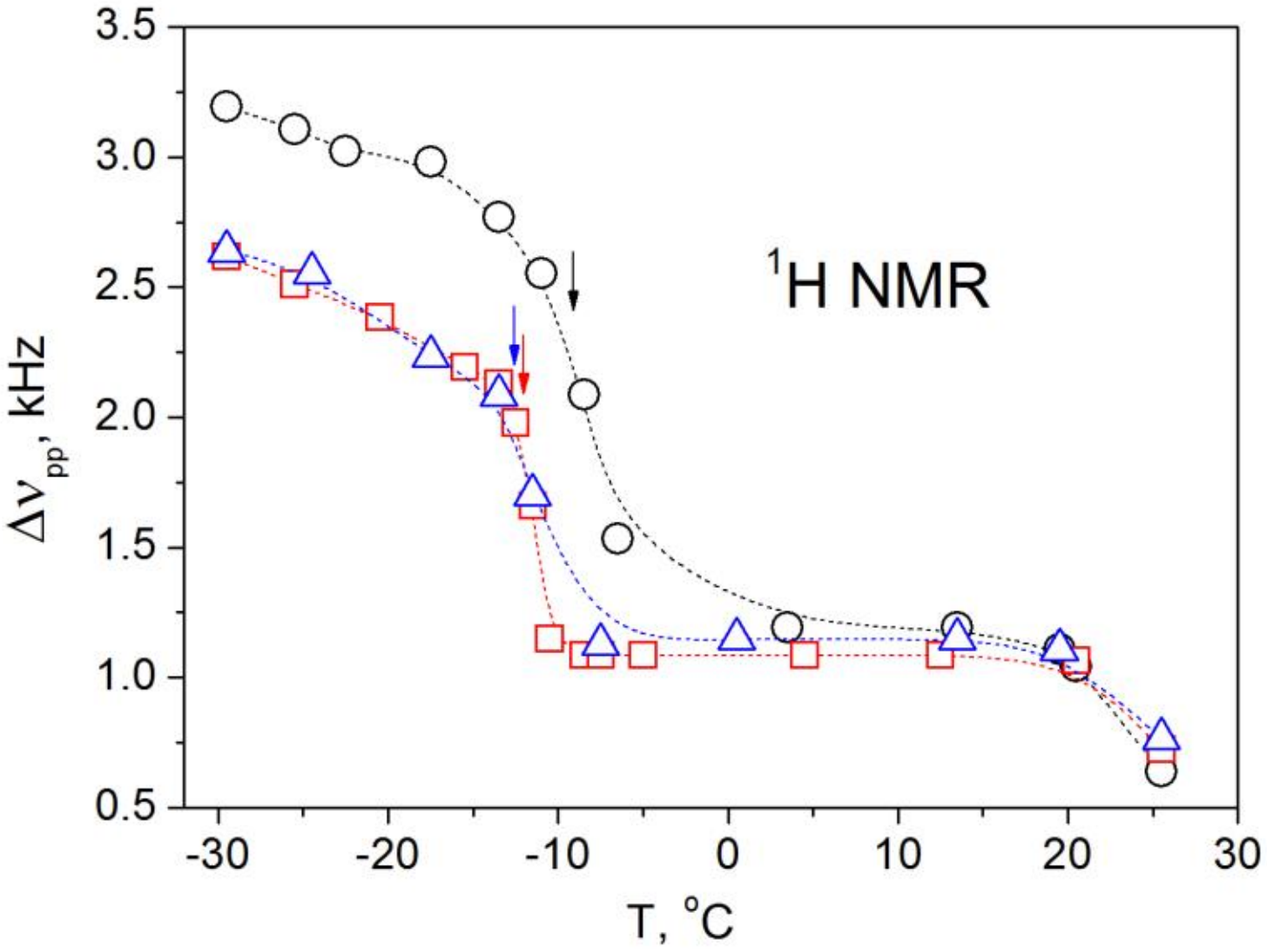

Figure 2. Temperature dependence of the proton doublet splitting $\Delta\nu_{pp}$ in native bovine tendon taken from a 5-year-old bull (black circles), and of those bathed for 3.5 hours in a 1-molar solution of KCl (blue triangles) and NaCl (red squares). Arrows indicate phase transition temperatures.

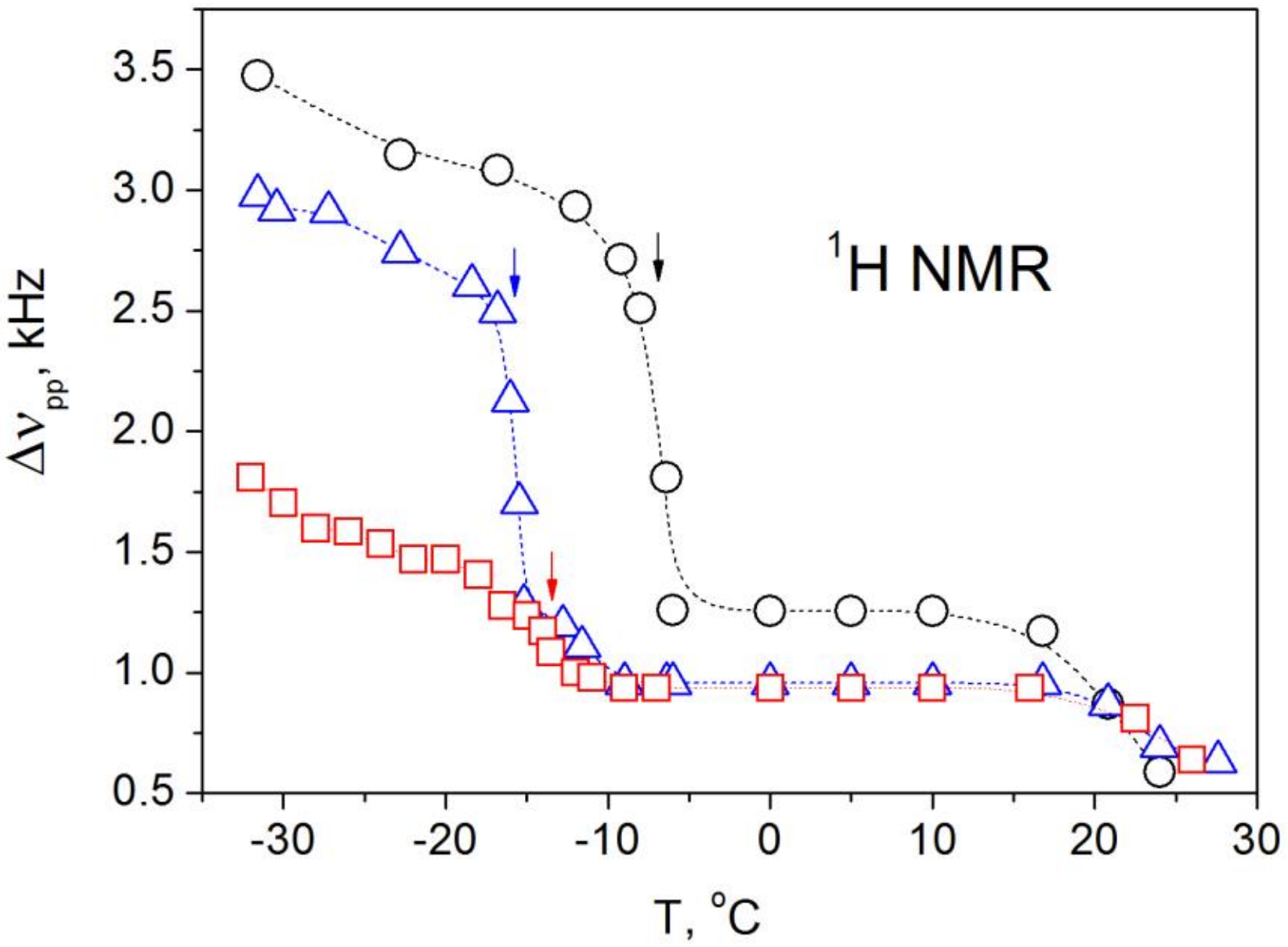

Figure 3. Temperature dependence of the proton doublet splitting $\Delta\nu_{pp}$ of native bovine tendon taken from a 6-year-old bull (black circles), and of those bathed for 16 hours in a 3-molar solutions of KCl (blue triangles) and NaCl (red squares). Arrows indicate phase transition temperatures.

The temperature dependences of the doublet splitting are presented in Figures 2 and 3. For the native collagen sample, a distinct jump is observed at –7 °C, corresponding to the phase transition. In the samples treated with salts, the phase transition shifts to lower temperatures relative to the untreated (native) collagen. Moreover, the magnitude of this shift increases with salt concentration. These results are consistent with previously reported dilatometric data [41].

Let us now consider the microscopic parameters derived from the NMR spectra. According to ref. [17], the phase transition is accompanied by a volume jump and is therefore a first-order transition. The doublet splitting during the transition from the high-temperature to the low-temperature phase increases from ~1 to ~3.4 kHz, which is far from that characteristic of "rigid" water molecules. This means that water in this temperature range does not freeze, as was previously assumed in [41]; water molecules remain mobile and continue to diffuse in the low-temperature phase, albeit with some changes in motion compared to the high-temperature phase. This may be due to changes in the water sublattice and in water-protein interactions.

The observed doublet structure arises from intramolecular dipole–dipole interactions between the protons within each water molecule. These interactions are partially, but not completely, averaged by the molecular motion of water molecules hydrogen-bonded to the protein surface and by exchange processes between these interfacial molecules and those in the hydration shell.

Hydrated collagen contains two types of water molecules. The first type consists of water molecules located between the collagen fibrils. These molecules are not tightly associated with the fibril surface and can be lost during tissue drying. The second type comprises structural water molecules situated between the polypeptide chains of the collagen triple helix. These are tightly bound through hydrogen bonds of the O–H···O and O–H···N types, linking the water molecules with the host matrix. These structural water molecules play a crucial role in stabilizing the triple-helical conformation by forming hydrogen-bonding bridges between amino acid residues on adjacent chains. The resulting hydration shell gives rise to the characteristic doublet structure observed in NMR spectra, which arises from intramolecular dipole–dipole interactions that are only partially averaged by molecular motion.

Proton exchange occurs both between the two water pools (loosely bound and structural water) and between bound water and collagen functional groups. The rate of exchange increases with rising temperature and water content, enhancing the mobility of protons within the matrix. The combined effects of diffusion and proton exchange lead to partial averaging of intramolecular dipolar interactions, producing the experimentally observed splitting values in NMR measurements.

In other words, the motion of water molecules in native collagen is not random but exhibits a certain degree of spatial and dynamical order. The averaged doublet splitting is in the range of 0.9–1.2 kHz for human, bovine, and rat collagen over the temperature range of 0 to 20 °C [16].

Migchelsen and Berendsen [24] proposed that the addition of certain salts containing proton-donating or proton-accepting ions to hydrated collagen alters the proton NMR spectra by increasing the rate of proton exchange between water molecules. This acceleration shortens the average lifetime of proton pairs of water in hydrated collagen fibers [23, 24].

Therefore, it is reasonable to assume that the observed change in phase transition temperature under the influence of salts is also related to the exchange processes catalyzed by sodium and potassium ions. As the exchange rate increases, the thermal motion of atoms becomes more intense. This hinders the transition from the high-temperature to the low-temperature phase, shifting it towards lower temperatures.

Next, we interpret the variations in doublet splitting $\Delta\nu_{pp}$ with temperature. As shown in Figures 2 and 3, both the magnitude of the doublet splitting at a given temperature and the phase transition temperature decrease upon treatment of collagen with NaCl and KCl, compared to the native sample, although the extent of this decrease varies among samples. This observation suggests a similar mechanism of interaction for both salts with the protein, consistent with previous studies by von Hippel & Wong and Berendsen & Migchelsen [12, 22, 43].

The magnitude of the doublet splitting in collagen NMR spectra is determined by the set of positions on the protein surface that a water molecule visits during diffusion [47, 48]. These positions include N-H groups of amino acid residues, OH groups of hydroxyproline, and the carbonyl oxygen atoms of glycine and hydroxyproline, all of which form hydrogen bonds with water molecules. While the overall protein structure is unlikely to change upon salt treatment, it is reasonable to assume that certain interaction sites—most likely carbonyl groups—are partially screened by $Na^+$ and $K^+$ ions or their aqua complexes via coordination bonds. Differences in the interactions of these ions and their aqua complexes with protein groups can lead to different averaging of local magnetic fields at hydrogen nuclei, resulting in variations in the observed doublet splitting.

Specifically, $Na^+$ and $K^+$ ions carry the same charge, but the smaller ionic radius and higher surface charge density of sodium [51-53] lead to a denser hydration shell, which reduces its electrostatic attraction to negatively charged protein groups. In contrast, potassium ions, with weaker hydration shells, are more readily attracted to oppositely charged sites on the protein surface. Adsorption of hydrated potassium ions can restrict the mobility of their aqua complexes, resulting in less averaging of dipolar interactions and, consequently, to greater doublet splitting compared to sodium ions, as observed experimentally.

Conversely, the experimentally observed decrease in doublet splitting after collagen treatment with salts may also reflect the formation of new water configurations. Since the sodium aqua complex is smaller than the potassium aqua complex, it can move more freely, causing greater averaging of dipolar interactions and, consequently, smaller doublet splitting in NaCl-treated collagen compared to KCl-treated collagen. This trend is consistent with our experimental observations.

## 4. Conclusion

We investigated the phase transition in native collagen of bovine Achilles tendon and examined the effect of KCl and NaCl salts on the transition temperature using solid-state NMR spectroscopy. Our results show that treatment with these salts leads to a decrease in the phase transition temperature. This phenomenon is explained by an increase in the rate of proton exchange between water molecules, as well as between those and the hydrogen atoms of the collagen matrix, with which water molecules form hydrogen bonds.

Furthermore, we discuss the potential shielding of protein surface sites visited by water molecules during diffusion by $Na^+$ and $K^+$ ions and their aqua complexes via coordination bonds. Differences in the interactions of sodium and potassium ions with these regions lead to different averaging of local magnetic fields on hydrogen nuclei, which is reflected in the observed variations in doublet splitting in the NMR spectra.

**Funding:** This research received no external funding.

**Data Availability Statement:** Data are contained within the article.

**Conflict of interest:** The authors declare no conflict of interest.

# Supplementary Material

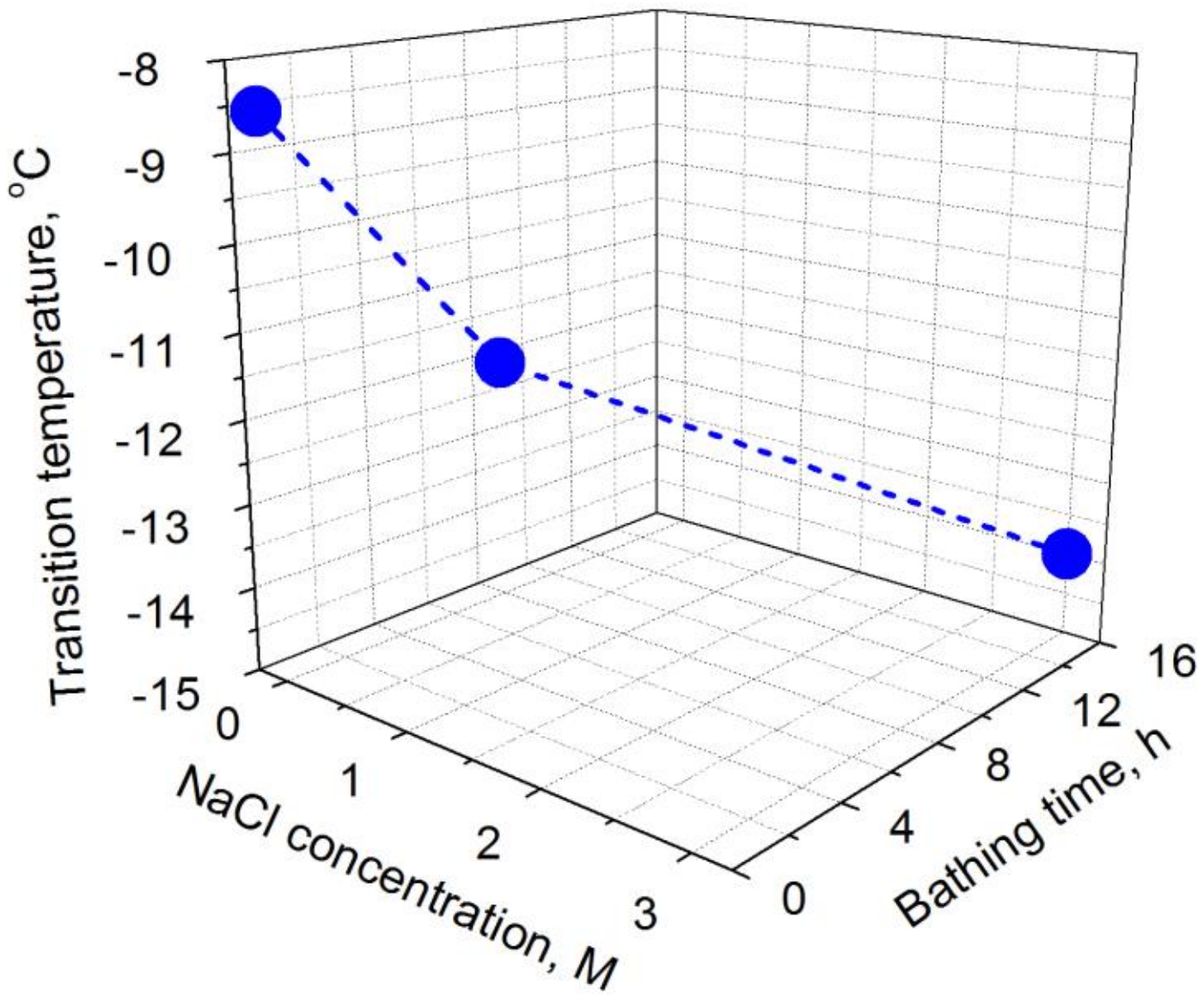

**Figure S1**. Dependence of the phase transition temperature in natural bovine collagen on the NaCl concentration and bathing time.